\documentclass{aa}  

\usepackage{graphicx}
\usepackage{txfonts}
\usepackage{lipsum}
\usepackage{subcaption}         
\usepackage{lscape}             
\usepackage{placeins}           
\usepackage{array,tabularx}
\usepackage{hyperref}

\usepackage{color, colortbl}

\usepackage{gensymb} 
\def\LP#1{}
\def\LP#1{{\color{blue} \textsl{\small $^{[LP]}[$#1$]$}}}  

\begin{document}
\nolinenumbers

   \title{The $\pi^1$ Gruis close binary system as seen by VLTI/MATISSE}
   \subtitle{New orbital constraints and the evolution of its plume-like structure}
   \titlerunning{The $\pi^1$ Gru binary system seen by VLTI/MATISSE} \authorrunning{Drevon et al.}

%
%
%

\author{
J. Drevon \inst{1,2},
L. Planquart \inst{3},
C. Paladini \inst{1},
L. Hamel \inst{4},
T. Khouri \inst{3},
N. Mowlavi \inst{5},
F. Herpin \inst{2},
J.P. Fonfría \inst{6},
L. Velilla-Prieto \inst{6},
P. Cruzalèbes \inst{7},
F. Millour \inst{7},
M. Montargès \inst{4},
N. Nardetto \inst{7},
C. Sánchez Contreras \inst{8},
S. Höfner \inst{9},
H. Olofsson \inst{3},
F. Lykou \inst{10},
F. Kerschbaum \inst{11},
M. Wittkowski \inst{12},
G. Weigelt \inst{13},
B. Lopez \inst{7},
J. Alonso-Hernandez \inst{8},
J. Hron \inst{11}}

\institute{
European Southern Observatory, Alonso de Córdova 3107, Vitacura, Santiago, Chile \and
Laboratoire d’astrophysique de Bordeaux, Univ. Bordeaux, CNRS, B18N, allée Geoffroy Saint-Hilaire, 33615 Pessac, France \and
Department of Physics and Astronomy, Chalmers University of Technology, SE-412 96 Gothenburg, Sweden \and
LIRA, Observatoire de Paris, Université PSL, Sorbonne Université, Université Paris Cité, CNRS, 92195 Meudon, France \and
Department of Astronomy, University of Geneva, Chemin Pegasi 51, 1290 Versoix, Switzerland \and
Institute of Fundamental Physics (CSIC), Department of Molecular Astrophysics, Madrid, Spain \and
Université Côte d’Azur, Observatoire de la Côte d’Azur, CNRS, Laboratoire Lagrange, France \and
Centro de Astrobiologia (CAB), CSIC-INTA, Spain \and
Department of Physics and Astronomy, Division of Uppsala University, Sweden \and
HUN-REN Konkoly Observatory, Budapest, Hungary \and
Department of Astrophysics, University of Vienna, Austria \and
European Southern Observatory, Karl-Schwarzschild-Str. 2, 85748 Garching bei München, Germany \and
Max Planck Institute for Radio Astronomy, Bonn, Germany
}

   \date{Received XXXXX XX, 20XX}

\abstract
{The mass loss of asymptotic giant branch (AGB) stars may be strongly affected by binary interactions, which produce complex circumstellar structures. The hierarchical triple system hosting the S-type AGB star $\pi^1$~Gru provides a valuable laboratory for investigating these processes, although the orbital properties of its closest companion ($\pi^1$~Gru~C) and the connection between its inner dusty environment and larger-scale structures remain uncertain.}
{Using interferometric data and new astrometric measurements, we aim to constrain the orbit of the closest companion of $\pi^1$~Gru: $\pi^1$~Gru~C and study the persistence and morphology of the plume-like dusty structure previously identified in the circumstellar environment.}
{We present 2026 VLTI/MATISSE observations at $11\,\mu$m and reconstruct images using the PYRA/MYTHRA and SQUEEZE software. We combine these new astrometric measurements with those from Gaia DR4 and previous interferometric observations, as well as with radial-velocity modeling, to derive an updated orbital solution.}
{Both image reconstruction methods recover the central stellar emission, the circum-companion environment at approximately 43\,mas from the primary, the previously reported plume-like structure, and a fainter dust clump at approximately 90\,mas. The updated orbital solution yields an inclination of $i=40\pm2^\circ$, significantly higher than that of the previously published solution and consistent with the gas kinematics derived from ALMA CO ($J=2-1$) observations.}
{These observations provide new constraints on the orbit of $\pi^1$~Gru~C and confirm the persistence of the plume-like dust structure between the 2022 and 2026 epochs. Further observations at high spatial resolution are required to establish the physical connection between the inner dust distribution and the larger-scale circumstellar structures.}

   \keywords{Stars: AGB and post-AGB – atmospheres – circumstellar matter – imaging – mass-loss – binaries}
   
   \maketitle
\nolinenumbers

\section{Introduction}
\label{sec:intro}

Mass loss during the asymptotic giant branch (AGB) phase plays a major role in stellar evolution and the chemical enrichment of the interstellar medium. Stellar pulsations and convective motions levitate material into the extended atmosphere, enabling dust condensation and subsequent wind acceleration through radiation pressure on dust grains. However, these mechanisms alone cannot explain the diversity of observed circumstellar morphologies. Binary interactions are increasingly recognized as key ingredients in shaping spiral patterns, equatorial density enhancements, and asymmetric outflows. In particular, gravitational focusing and wind Roche-lobe overflow can locally enhance the gas density, potentially favoring dust formation. However, the interplay between atmospheric dynamics, binary interactions, and dust formation remains poorly understood. Multi-epoch, high-angular-resolution observations are therefore essential to disentangle transient atmospheric phenomena from persistent companion-induced structures \citep{Mauron2006,Decin2020, Danilovich2025}.

The \object{$\pi^1$~Gruis} system located at a distance of 163.53\,$\pm$\,3.6\,pc \citep{refId0} provides a particularly valuable laboratory for investigating these processes. It is a hierarchical system consisting of an AGB star (\object{$\pi^1$~Gru~A}) hosting a close main-sequence companion (\object{$\pi^1$~Gru~C}) at about 40\,mas \citep{Homan2020}, as well as a wider companion (\object{$\pi^1$~Gru~B}) at an angular distance of approximately $2.8$~arcsec \citep{Feast1953, Wycoff2006}. The closest companion $\pi^1$~Gru~C has been associated with the large-scale spiral structure observed around the system \citep{Mayer2014}. Atacama Large Millimeter/submillimeter Array (ALMA, \cite{Wootten2009}) continuum observations by \cite{Homan2020} subsequently provided the first direct detection of $\pi^1$~Gru~C through image reconstruction and revealed the complex circumstellar gas morphology (spiral structure and high-velocity bipolar outflows). More recently, observations with the Very Large Telescope Interferometer (VLTI) using the Multi AperTure mid-Infrared SpectroScopic Experiment (MATISSE, \cite{Lopez2022}) resolved the innermost dusty environment, providing evidence consistent with wind Roche-lobe overflow and revealing a plume-like structure that may connect the companion's immediate surroundings to the more extended circumstellar structures \citep{Drevon2026}. The angular scales of the system make it particularly well suited for interferometric studies. The photospheric angular diameter of $\pi^1$~Gru~A, measured using a uniform-disk model, is $18.37 \pm 0.18$~mas in the $H$ band, with an effective temperature of $T_{\rm eff}=3200\pm200$\,K \citep{Paladini2017}.

Despite the growing body of observations and studies, the orbital motion of $\pi^1$~Gru~C remains uncertain. Recently, \cite{Montarges2023, Montarges2025}  identified with SPHERE/ZIMPOL an extended feature resembling a spiral tail and derived an eccentric orbit, with a semi-major axis of $7.1 \pm0.6$~au using a distance of 162 $\pm$ 12~pc \citep{Gaia2023}, an eccentricity of $e=0.35^{+0.18}_{-0.17}$, and a period of $11.0^{+1.7}_{-1.5}$~yr. Their analysis adopted an inclination prior of $38\pm3^\circ$, taken from \cite{Homan2020}. In contrast, \cite{Esseldeurs2025} found a circular orbit to be statistically preferred, deriving a semi-major axis of $6.8\pm0.5$~au using their distance estimation of $180\pm10$\,pc, a period of $11.8\pm1.8$~yr, and a substantially lower inclination of $11\pm7^\circ$. These differences, particularly in eccentricity and inclination, affect the three-dimensional interpretation of the system and the relationship between the companion's orbital motion and the observed circumstellar structures. Additional astrometric measurements are therefore needed to better constrain the orbit and assess its consistency with the available interferometric and millimeter observations. 

In this letter we focus the study on the binary companion location and dust environment of $\pi^1$~Gru, therefore we present the 2026 VLTI/MATISSE observations of $\pi^1$~Gru at $11\,\mu$m, where the companion's dusty environment is particularly prominent \citep{Sacuto2008, Drevon2026}. We combine the 2026 MATISSE astrometry with the previous 2022 published measurements, Gaia DR4 astrometry \citep{refId0}, and radial velocities to derive updated orbital constraints for $\pi^1$~Gru~C. We also investigate the persistence of the plume-like structure identified in previous observations and its possible connection to the larger-scale circumstellar environment.

\section{Observations}

We used the VLTI/MATISSE instrument \citep{Lopez2022} through Guaranteed Time Observations (GTO) access (Program ID 117.29LS) to obtain new observations of the close circumstellar environment of $\pi^1$~Gru in 2026. These observations aim to assess the persistence of the plume-like structure and derive a new astrometric position of the companion from image reconstruction. Together with previous astrometric measurements from ALMA and the 2022 MATISSE observations, this new data point provides additional constraints on the companion's orbital motion and helps discriminate between competing orbital solutions. Furthermore, we incorporate the new astrometric measurements of $\pi^1$~Gru from Gaia DR4 \cite{refId0} into our analysis, further expanding the observational dataset used to constrain the orbital solution.

Although observations were obtained in both $L$ and $N$ bands, this work focuses on the $N$-band data at 11\,$\mu$m, where the circum-companion dust emission, composed of alumina and silicates \citep{Sacuto2008}, and the plume-like shape are most contrasted \citep{Drevon2026}. The SMALL (A0-B2-D0-C1), MEDIUM (A0-B5-D0-G1), and LARGE (A0-G1-J2-K0) configurations provided ($u$,$v$)-plane coverage suitable for image reconstruction (Tables~\ref{tab:logsLM} and \ref{tab:calib}; Fig.~\ref{fig:uv-plane}a).

The observations span approximately three months, corresponding to only 2.2\% of the companion's 11-year orbital period \citep{Esseldeurs2025} and sample nearly the opposite phase of the 195-day pulsation cycle \citep{Mayer2014} compared to the previous 2022 MATISSE observations. The companion's orbital motion can therefore be neglected over the 2026 observing campaign, whereas pulsation-induced variations may contribute to differences between the 2022 and 2026 reconstructed images.

Calibrators were selected using the MDFC catalogue \citep{Cruzalebes2019} to avoid infrared excess and variability (cf. Table\ref{tab:calib}). Data were reduced with version 2.0.2 of the ESO MATISSE pipeline\footnote{\url{https://www.eso.org/sci/software/pipe_aem_table.html}} and \texttt{mat-tools} version 0.6\footnote{\url{https://github.com/Matisse-Consortium/tools}} to obtain the calibrated squared visibilities ($V^2$) and closure phase (CP).

\subsection{Radial velocities}\label{sec:RVs}
We extracted radial velocities (Rvs) of $\pi^1$~Gru~A from spectra taken in 2026 with the spectrograph CORALIE installed on the 1.2m “Swiss” Leonhard Euler telescope at La Silla Observatory \citep{Queloz2000}. We computed the RVs by cross-correlating the observed spectra with a mask of atomic lines (\ion{Fe}{i}, \ion{Mg}{i}, \ion{Ca}{i}). The values are listed in Table~\ref{tab:logCORALIE} and correspond to the mean and standard deviation of a Gaussian fit to the resulting cross-correlation function.
To this, we also added archival Rvs obtained with the CORAVEL from \cite{VanEck2000}.

\begin{figure}[ht!]
    \centering
    \includegraphics[width=0.98\linewidth]{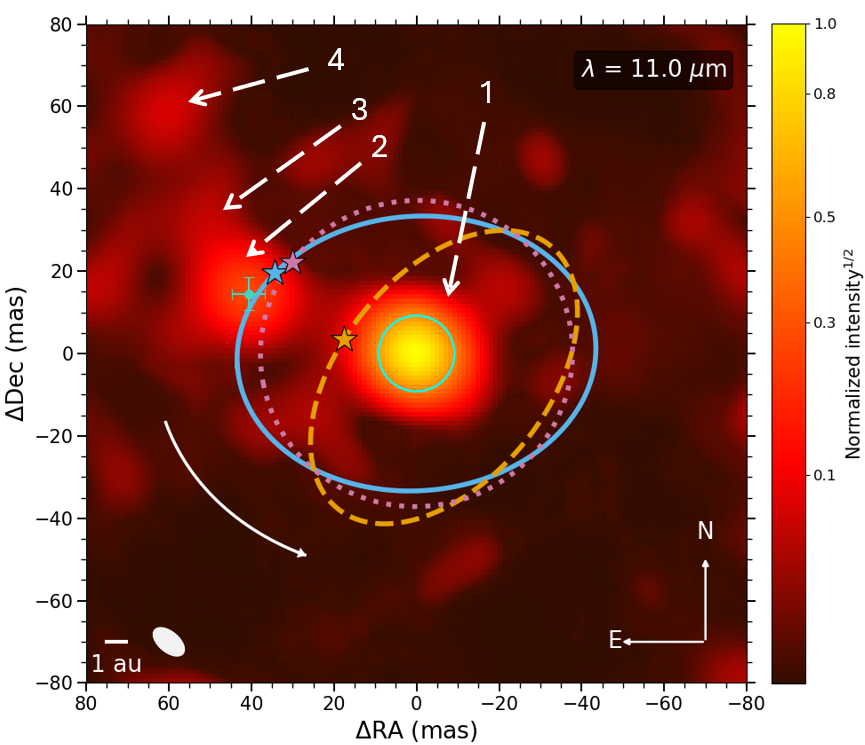}
    \caption{Square-root intensity map of the 11\,$\mu$m MATISSE reconstruction with the orbital solutions from this work (blue), \citet{Montarges2025} (dashed yellow), and \citet{Esseldeurs2025} (dotted pink). Stars mark the predicted 2026 companion positions, while the cyan point indicates the new 2026 MATISSE astrometry point. The cyan circle represents the $H$-band stellar diameter \citep{Paladini2017}. The white curved arrow indicates the orbital motion and the white dashed lines indicate the four emission features discussed in the text. The synthesised beam and 1-au scale bar are shown in white. See Fig.~\ref{fig:images} for a direct comparison with \texttt{SQUEEZE} reconstructions and Fig.~\ref{fig:binarys_a} and \ref{fig:binarys_b} for a direct comparison with the interferometric and Gaia astrometric points.}
    \label{fig:image_tot}
\end{figure}

\section{Image Reconstruction}

\subsection{The method}

Image reconstruction was performed using the \texttt{PYRA}/\texttt{MYTHRA} framework \citep{Drevon2026_2}, built around the MiRA software developed by the JMMC \citep{Thiebaut2008}. \texttt{PYRA} explores the reconstruction parameter space (hyperparameters, field of view (FoV), and pixel scale), while \texttt{MYTHRA} statistically selects the best-performing reconstructions and derives the final image from their mean. We used a parametric model composed of two Gaussians, representing both the AGB star and the companion, as an initial guess for the image reconstruction. This model only initializes the optimization and is not imposed as a prior, allowing the reconstruction to depart freely from the initial geometry.

The best-performing reconstruction yielded $\chi^2_{V^2}=1.39$ and $\chi^2_{\mathrm{CP}}=0.61$, corresponding to a global $\chi^2=1.08$ (Figs.~\ref{fig:image_tot}, \ref{fig:uv-plane}, and \ref{fig:v2cp}). To independently assess the robustness of the recovered structures, we performed a second reconstruction using \texttt{SQUEEZE} \citep{Baron2010}, which yielded a global $\chi^2=2.19$ ($\chi^2_{V^2}=3.01$, $\chi^2_{\mathrm{CP}}=0.97$) without providing an initial image to the image reconstruction code (Fig.~\ref{fig:images}). The agreement between both methods supports the robustness of the reconstructed morphology.

\subsection{Image Description} \label{sec:desc}

The reconstructed images reveal four predominant structures in the circumstellar environment, labelled (1), (2), (3), and (4) in Fig.~\ref{fig:image_tot}. The first (1) is a central component elongated towards the north-east. The second (2) is another elongated component located north-east of the central source at ($\Delta$RA, $\Delta$DEC)\,=\,(41,14)\,mas, corresponding to a separation of approximately 43\,mas and a linear intensity contrast of 30\%. A third, fainter emission feature (3), with a contrast of 5\%, is detected north of the companion. Finally, a fourth emission feature (4) is detected further north at ($\Delta$RA, $\Delta$DEC) = (66,61)\,mas, corresponding to a separation of approximately 90\,mas from the central source and an intensity contrast of 10\%. The positional uncertainties of the reconstructed structures are estimated as half the synthesised beam size at 11\,$\mu$m, corresponding to approximately 4\,mas.

\section{Orbital Constraints}


To compute a new orbital solution, we use the software package \texttt{BINARYS}, developed by \cite{Leclec2023}, which simultaneously fits relative astrometry (here determined from the relative positions of $\pi^1$\,Gru\,C from published ALMA \citep{Esseldeurs2025}, 2022 MATISSE, and the new 2026 MATISSE images presented in this work, as shown in Fig.~\ref{fig:image_tot}),  astrometric transit measurements from Gaia DR4 \cite{refId0}, transit data from Hipparcos (new reduction, \citealt{vanLeeuwen2007A&A...474..653V}),  and RVs (see Sect. \ref{sec:RVs}). The fitting strategy is described in Appendix~\ref{appendix:binarys}, and the final orbital parameters are listed in Table~\ref{tab:orbital_parameters}. 

\begin{table}[ht]
    \centering
    \caption{Derived orbital parameters of the system.}
    \begin{tabular}{lr}
    \hline
    Parameters & Median $\pm 1\sigma$ \\
    \hline
    \hline
        $P$ [yr] & $11.87 \pm 0.05$ \\
        $e$ & $0.036 \pm 0.019$ \\
        $i$ [\degree] & $40 \pm 2$ \\
        $\Omega$ [\degree] & $94 \pm 2$ \\
        $a$ [mas] & $43.5 \pm 1.1$ \\
        $a$ [au]\tablefootmark{a} & $6.83 \pm 0.06$ \\
        $M_2$ [$M_\odot$] & $1.14 \pm 0.06$ \\
        $T_0$ [yr] & $2016.03 \pm 0.1$ \\
    \hline
    \end{tabular}

    \tablefoot{$P$ is the orbital period, $e$ the eccentricity,
    $a$ the semi-major axis, $i$ the inclination, $M_2$ the mass of $\pi^1$~Gru~C, $\Omega$ the
    longitude of the ascending node, and $T_0$ the epoch of
    ascending node passage.
    \tablefoottext{a}{The conversion from mas to au is based
    on the distance derived from the orbital fit, as discussed
    in Appendix~\ref{appendix:binarys}.}
    }
    \label{tab:orbital_parameters}
\end{table}

The eccentricity is consistent with a circular orbit. The alignment between the orbit orientation (given by $i$ and $\Omega$) and the orientation of the large-scale circumstellar environment (spiral structure and high-velocity bipolar outflows, cf. Fig.~\ref{fig:stereogram}) implies that the large-scale morphology is shaped by the companion and, more specifically, the bipolar outflow is induced by the companion and can be anchored perpendicularly to the orbital plane, as expected from the simulation (e.g. \citealt{Malfait2021}).  


\section{ Discussion }

As described in Sect.~\ref{sec:desc}, both image reconstruction algorithms reveal four predominant structures in the 11\,$\mu$m emission associated with silicate and alumina dust. The first is a slightly elongated central bright component associated with the primary star $\pi^1$~Gru~A. The second is an extended structure located to the north-east, associated with the dusty environment of $\pi^1$~Gru~C. The third is a tail-like feature extending from the circum-companion environment, while the fourth is a potentially distinct dust clump located in the wake of the companion.

\subsection{The structures observed in the $\pi^1$~Gru environment}

As previously reported by \cite{Drevon2026}, the central source exhibits an elongation that may be directly linked to the binary companion (Figure~\ref{fig:image_tot}, (1)). This elongation is also observed in the 2026 observations, despite the significant difference in pulsation phase between the two epochs. Although the reconstructed images are not convolved with the interferometric beam, anisotropies in the $(u,v)$-plane coverage may affect the reconstructed morphology. However, the persistence of the elongation towards the companion at both epochs supports a physical origin. Its persistence suggests that it is not solely driven by stellar pulsation, but may instead be related to the binary interaction and the associated WRLOF process \citep{Homan2020}.\\
In Figure~\ref{fig:images}, both \texttt{PYRA}/\texttt{MYTHRA} and \texttt{SQUEEZE} recover an elongated circum-companion environment and a plume-like structure (Figure~\ref{fig:image_tot}, (2) and (3)), supporting the interpretation proposed by \cite{Drevon2026}. Its trailing orientation and position are consistent with the feature identified in the 2022 MATISSE observations and with the larger-scale tail structures observed using SPHERE/ZIMPOL \citep{Montarges2023}. \\
A third, spatially distinct dust clump is revealed by both reconstruction algorithms (Figure~\ref{fig:image_tot}, (4)). Its position relative to the dirty beam (Fig.~\ref{fig:uv-plane}) argues against a simple reconstruction artifact. Located in the wake of the plume-like structure, this clump may trace an overdensity of dust originating from the circum-companion environment. It could result from material expelled or redistributed during enhanced mass loss \cite{Montarges2023}, potentially associated with convective activity at the stellar surface \citep{Paladini2017} and shaped by the gravitational potential induced by the companion. Although its origin remains uncertain, this feature may provide a link between binary interaction, dust formation, and the larger-scale circumstellar morphology.

\subsection{The new orbital parameters}

Our orbital solution described in Table~\ref{tab:orbital_parameters} provides improved precision thanks to the additional Gaia DR4 astrometric constraints and the new MATISSE point with respect to \cite{Esseldeurs2025}. Our main difference is an inclination of $i=40 \pm 2^\circ$, significantly higher than the previous value of $11\pm7^\circ$. This inclination is consistent with the $38\pm3^\circ$ inclination inferred from the large-scale ALMA morphology \citep{Homan2020}.

The orbital solution of \cite{Montarges2025} also appears less consistent with the new MATISSE observations. Finally, our solution agrees with the older MID-infrared Interferometric instrument (MIDI, \cite{LeBouquin2011}) observations of \cite{Paladini2017}, whose elongated Gaussian model is aligned with the predicted companion position. Overall, these results provide a consistent interpretation of the available interferometric, astrometric, and ALMA gas kinematic observations observed at larger scales (Fig.~\ref{fig:stereogram}).

\section{Conclusions}
We present new 2026 VLTI/MATISSE observations of $\pi^1$~Gru at $11\,\mu$m, revealing four main dust structures in its inner circumstellar environment. The persistence of the central elongation towards the companion at both epochs, despite their different pulsation phases, favours a binary-induced deformation over transient atmospheric phenomena. The 2026 image reconstructions also confirm the persistence of the dusty circum-companion environment with the plume-like feature observed in 2022, as well as the presence of a fainter, more distant dust clump whose origin remains uncertain but appears compatible with the development of the spiral structure. These observations demonstrate the presence of the plume-like structure at epochs separated by four years, providing new constraints on its persistence and formation mechanisms. These findings make $\pi^1$~Gru a particularly promising laboratory for testing hydrodynamical models of binary-induced circumstellar structures through high-angular-resolution VLTI/MATISSE observations.

Combining the new MATISSE astrometry with those of \cite{Drevon2026}, Gaia DR4 astrometry, Hipparcos, ALMA, and radial velocities, we derive updated orbital constraints for $\pi^1$~Gru~C, with a period of $11.87\pm0.05$\,yr, a circular orbit with an orbital separation of $6.83\pm0.06$\,au, and an inclination of $40\pm2^\circ$. The higher inclination is consistent with the angle prediction from \cite{Homan2020} based on the large-scale circumstellar morphology observed with ALMA. Further observations will be required to refine the orbital parameters of the companion and establish the physical connection between the plume, the dust clump, and the larger-scale circumstellar structures.

\begin{acknowledgements}
J.D. acknowledges support from ESO through its Fellowship Programme. L.P. acknowledges support from the Olle Engkvist Foundation under project 229-0368. This work used the Jean-Marie Mariotti Center SearchCal service (\url{http://www.jmmc.fr/searchcal}), co-developed by LAGRANGE and IPAG, and the SIMBAD and VizieR databases operated at CDS, Strasbourg, France (\url{http://cdsweb.u-strasbg.fr}).
This work presents results from the European Space Agency (ESA) space mission Gaia (\url{https://www.cosmos.esa.int/gaia}). Gaia data are processed by the
Gaia Data Processing and Analysis Consortium (DPAC). Funding for the DPAC is provided by national institutions, in particular the institutions participating in the Gaia MultiLateral Agreement (MLA). CSC's work is part of the I+D+i project PID2023-146056NB-C22 funded by Spanish MCIN/AEI/10.13039/501100011033. SH acknowledges support from the Knut and Alice Wallenberg Foundation under grant no. KAW 2023.0314. L.V-P. acknowledges grants PID2025-169994NB-I00 and RYC2023-045648-I funded by MICIU/AEI/
10.13039/501100011033 and ESF+. Based on observations collected at the European
Southern Observatory under ESO programmes
ID 117.29LS.

\end{acknowledgements}

\begingroup
\small
\bibliographystyle{aa}
\bibliography{bibliography}
\endgroup

\begin{appendix}

\onecolumn

\section{Observation logs}\label{appendix:log}

\begin{table}[ht!]
    \centering
    \onehalfspacing
    \caption{Log of the MATISSE observations of $\pi^1$ Gru.}
    \resizebox{0.70\linewidth}{!}{%
    \begin{tabular}{cccccccc}
      Date & Time [UT] & AT stations\tablefootmark{a} & Name
      & Seeing ["] & $\tau_0$ [ms]\tablefootmark{b}
      & FT\tablefootmark{c} & BCD\tablefootmark{d} \\
      \hline\hline
      2026-06-09 & 07:28:34 & A0-G1-J2-K0 & $\pi^1$ Gru & 0.72 & 2.7 & 0.76 & 2,4 \\
      2026-06-09 & 07:54:27 & A0-G1-J2-K0 & $\nu$ Tuc & 0.61 & 3.2 & 1.00 & 1,2,3,4 \\
      2026-06-09 & 08:30:52 & A0-G1-J2-K0 & $\pi^1$ Gru & 0.64 & 3.8 & 0.70 & 1,2,3,4 \\
      \hline
      2026-06-11 & 07:33:07 & A0-G1-J2-K0 & $\pi^1$ Gru & 0.91 & 2.5 & 1.00 & 1,2,4 \\
      2026-06-11 & 07:56:45 & A0-G1-J2-K0 & $\nu$ Tuc & 1.02 & 2.5 & 1.00 & 1,2,3,4 \\
      \hline
      2026-06-13 & 06:29:58 & A0-B2-D0-C1 & $\nu$ Tuc & 0.90 & 2.5 & 1.00 & 1,2,3,4 \\
      2026-06-13 & 06:51:50 & A0-B2-D0-C1 & $\pi^1$ Gru & 0.90 & 2.5 & 1.00 & 1,2,3,4 \\
      2026-06-13 & 07:15:59 & A0-B2-D0-C1 & $\nu$ Tuc & 0.99 & 2.2 & 1.00 & 1,2,3,4 \\
      2026-06-13 & 07:38:23 & A0-B2-D0-C1 & $\pi^1$ Gru & 0.78 & 2.5 & 1.00 & 1,2,3,4 \\
      2026-06-13 & 08:01:40 & A0-B2-D0-C1 & $\eta$ Scl & 0.76 & 2.5 & 1.00 & 1,2,3,4 \\
      2026-06-13 & 08:23:41 & A0-B2-D0-C1 & $\pi^1$ Gru & 0.79 & 2.4 & 1.00 & 2,3,4 \\
      2026-06-13 & 08:47:19 & A0-B2-D0-C1 & $\eta$ Scl & 0.74 & 2.9 & 1.00 & 1,2,3,4 \\
      2026-06-13 & 09:09:22 & A0-B2-D0-C1 & $\pi^1$ Gru & 0.52 & 3.7 & 1.00 & 1,2,3,4 \\
      \hline
      2026-06-15 & 05:30:20 & A0-B2-D0-C1 & $\nu$ Tuc & 0.78 & 3.8 & 1.00 & 1,2,3,4 \\
      2026-06-15 & 05:53:09 & A0-B2-D0-C1 & $\pi^1$ Gru & 1.00 & 2.6 & 1.00 & 1,2,3,4 \\
      2026-06-15 & 06:16:30 & A0-B2-D0-C1 & $\eta$ Scl & 0.96 & 2.3 & 0.98 & 1,2,3,4 \\
      2026-06-15 & 06:38:49 & A0-B2-D0-C1 & $\pi^1$ Gru & 0.83 & 3.4 & 1.00 & 1,2,3,4 \\
      2026-06-15 & 08:40:10 & A0-B2-D0-C1 & $\nu$ Tuc & 0.70 & 2.9 & 1.00 & 1,2,3,4 \\
      2026-06-15 & 09:04:00 & A0-B2-D0-C1 & $\pi^1$ Gru & 0.91 & 2.6 & 1.00 & 1,2,3,4 \\
      \hline
      2026-06-17 & 08:23:07 & A0-B2-J2-C1 & $\pi^1$ Gru & 0.74 & 2.8 & 1.00 & 1,2,3,4 \\
      2026-06-17 & 08:47:54 & A0-B2-J2-C1 & $\omega$ Cap & 0.58 & 3.9 & 1.00 & 1,2,3,4 \\
      \hline
      2026-06-21 & 08:00:09 & A0-G1-J2-K0 & $\pi^1$ Gru & 0.80 & 3.0 & 0.80 & 1,3 \\
      2026-06-21 & 08:26:50 & A0-G1-J2-K0 & $\nu$ Tuc & 0.85 & 2.4 & 1.00 & -- \\
      \hline
      2026-07-10 & 08:12:19 & A0-G1-J2-K0 & $\pi^1$ Gru & 0.69 & 4.5 & 1.00 & 1,2,3,4 \\
      2026-07-10 & 08:38:19 & A0-G1-J2-K0 & $\omega$ Cap & 0.70 & 4.2 & 1.00 & 1,2,3,4 \\
      \hline
      2026-07-11 & 04:59:51 & A0-G1-J2-K0 & $\pi^1$ Gru & 0.67 & 4.5 & 1.00 & 1,2,3,4 \\
      2026-07-11 & 05:44:32 & A0-G1-J2-K0 & $\omega$ Cap & 0.62 & 5.5 & 1.00 & 1,2,3,4 \\
      2026-07-11 & 07:40:12 & A0-G1-J2-K0 & $\pi^1$ Gru & 0.76 & 3.8 & 0.98 & 1,2,3,4 \\
      2026-07-11 & 08:01:59 & A0-G1-J2-K0 & $\nu$ Tuc & 1.11 & 2.6 & 1.00 & 1,2,3,4 \\
      2026-07-11 & 08:34:15 & A0-G1-J2-K0 & $\pi^1$ Gru & 0.76 & 3.7 & 1.00 & 1,2,3,4 \\
      2026-07-11 & 09:04:01 & A0-G1-J2-K0 & $\omega$ Cap & 0.90 & 4.0 & 1.00 & 1,2,3,4 \\
      \hline
      2026-08-02 & 05:57:55 & A0-B2-D0-C1 & $\eta$ Scl & 0.76 & 2.5 & 1.00 & 1,2,3,4 \\
      2026-08-02 & 06:21:36 & A0-B2-D0-C1 & $\pi^1$ Gru & 0.72 & 3.5 & 1.00 & 1,2,3,4 \\
      2026-08-02 & 07:40:27 & A0-B2-D0-C1 & $\pi^1$ Gru & 0.85 & 2.6 & 1.00 & 1,2,3,4 \\
      2026-08-02 & 08:29:33 & A0-B2-D0-C1 & $\nu$ Tuc & 0.85 & 3.5 & 1.00 & 1,2,3,4 \\
      2026-08-02 & 08:53:51 & A0-B2-D0-C1 & $\pi^1$ Gru & 0.81 & 2.6 & 1.00 & 1,2,3,4 \\
      \hline
      2026-08-04 & 09:22:47 & A0-B2-D0-C1 & $\eta$ Scl & 0.80 & 3.4 & 1.00 & 1,2,3,4 \\
      2026-08-04 & 10:06:18 & A0-B2-D0-C1 & $\pi^1$ Gru & 0.72 & 3.4 & 1.00 & 1,2,3,4 \\
      \hline
      2026-09-07 & 07:20:09 & A0-B5-D0-G1 & $\pi^1$ Gru & 0.73 & 3.4 & 0.98 & 1,2,3,4 \\
      2026-09-07 & 07:45:23 & A0-B5-D0-G1 & $\eta$ Scl & 0.84 & 4.3 & 1.00 & 1,2,3,4 \\
      \hline
      2026-09-12 & 04:27:06 & A0-B5-D0-G1 & $\pi^1$ Gru & 0.67 & 4.7 & 0.98 & 1,2,3,4 \\
      2026-09-12 & 04:49:04 & A0-B5-D0-G1 & $\nu$ Tuc & 0.70 & 4.6 & 1.00 & 1,2,3,4 \\
      2026-09-12 & 05:21:38 & A0-B5-D0-G1 & $\pi^1$ Gru & 0.55 & 5.9 & 1.00 & 1,2,3,4 \\
      2026-09-12 & 05:43:21 & A0-B5-D0-G1 & $\eta$ Scl & 0.58 & 5.3 & 1.00 & 1,2,3,4 \\
    \end{tabular}%
    }
    \label{tab:logsLM}
    \tablefoot{%
      \tablefoottext{a}{AT (Auxiliary Telescope) shows the different configurations used in these observations.}
      \tablefoottext{b}{$\tau_0$ stands for the coherence time.}
      \tablefoottext{c}{FT stands for the mean fringe-tracking ratio for each exposure; values above 0.70 are considered very good.}
      \tablefoottext{d}{The numbers 1, 2, 3, and 4 in the Beam Commuting Device (BCD) column correspond to BCD IN-IN, IN-OUT, OUT-IN, and OUT-OUT, respectively. Missing BCD configurations did not pass quality control.}
    }
\end{table}

\begin{table}[ht!]
    \centering
    \onehalfspacing
    \caption{Properties of the interferometric calibrators from the Mid-infrared stellar Diameters and Fluxes compilation Catalog (MDFC) \citep{Cruzalebes2019} used to calibrate the data.}
    \small
    \begin{tabular}{c|c|c|c|c}
      Name & Spectral Type & Angular diameter [mas]
      & $L$-band flux (\#) [Jy] & $N$-band flux (\#) [Jy] \\
    \hline\hline
        \object{$\nu$~Tuc} & M4III & 7.60 $\pm$ 0.75 & 244 $\pm$ 125 (3) & 41 $\pm$ 1 (5) \\
        \object{$\eta$~Scl} & M2/3III & 6.30 $\pm$ 0.50 & 228 $\pm$ 66 (3) & 41 $\pm$ 8 (5) \\
        \object{$\omega$~Cap} & M0IIIBa0.5 & 5.16 $\pm$ 0.50 & 248 $\pm$ 18 (3) & 34 $\pm$ 4 (5) \\    \end{tabular}
    \label{tab:calib}
    \tablefoot{We regrouped for each calibrator the spectral type, angular diameter, $L$-band and $N$-band fluxes, and the associated uncertainties; the number of photometric observations used to estimate each quantity is given in parentheses.}
\end{table}

\begin{table}[h]
    \centering
    \caption{Radial-velocity measurements analyzed}
    \begin{tabular}{rrr}
        MJD [days] & RV [km/s] & err [km/s] \\
    \hline
    \hline
60977.1 &-6.75& 0.12 \\
60978.1 &-6.73& 0.11 \\
61054.0 &-3.83& 0.16 \\
61127.4 &-5.55& 0.21 \\
61156.4 &-4.75& 0.15 \\
61173.3 &-4.07& 0.13 \\
61191.4 &-3.02& 0.11 \\
61224.3 &-1.88& 0.11 \\
61225.2 &-1.86& 0.11 \\
61276.2 &-0.99& 0.12 \\
61279.2 &-0.96& 0.12 \\
         
    \end{tabular}
    
    \label{tab:logCORALIE}
\end{table}
\FloatBarrier

\section{Image Reconstruction}\label{appendix:reconstruction}

\begin{figure}[ht!]
    \centering
    \includegraphics[width=0.90\linewidth]{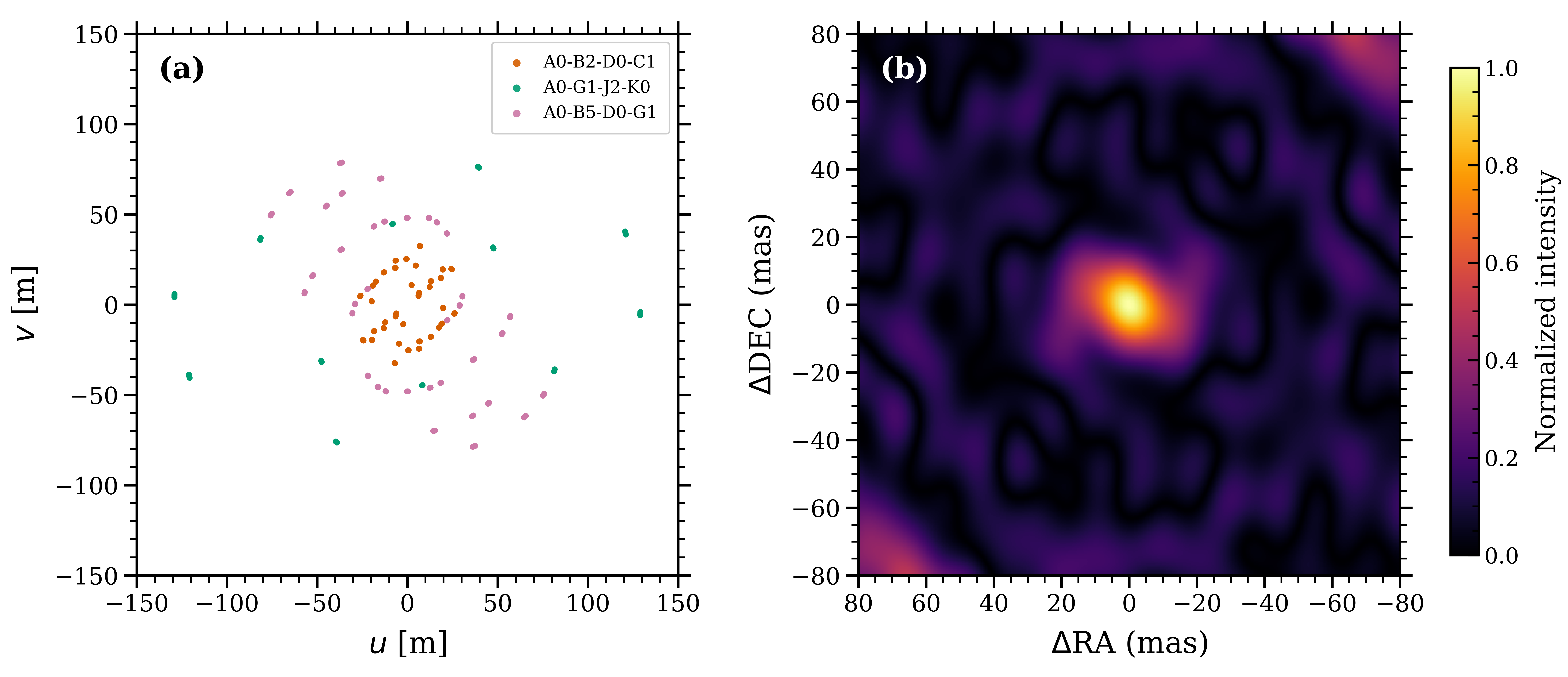}
    \caption{Panel (a): $(u,v)$-plane coverage of the VLTI/MATISSE data obtained during observations with the small (A0-B2-D0-C1), medium (A0-B5-D0-G1), and large (A0-G1-J2-K0) AT configurations. Panel (b): dirty beam.}
    \label{fig:uv-plane}
\end{figure}

\begin{figure}[ht!]
    \centering
    \includegraphics[width=0.98\linewidth]{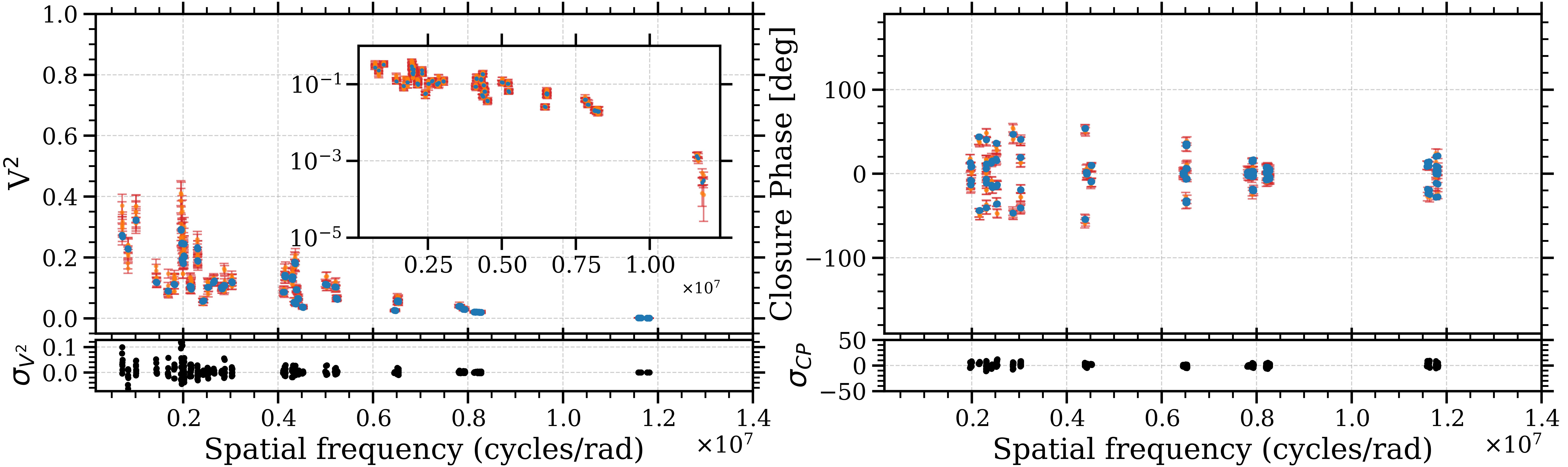}
    \caption{Representation of the MATISSE observations (orange) and the MiRA-reconstructed observables (blue) at 11\,$\mu$m. For each panel, the left plot shows the squared visibilities (with a logarithmic inset in the top-right corner), and the right plot compares the observed and reconstructed closure phases.}
    \label{fig:v2cp}
\end{figure}

\begin{figure}[ht!]
    \centering
    \includegraphics[width=0.98\linewidth]{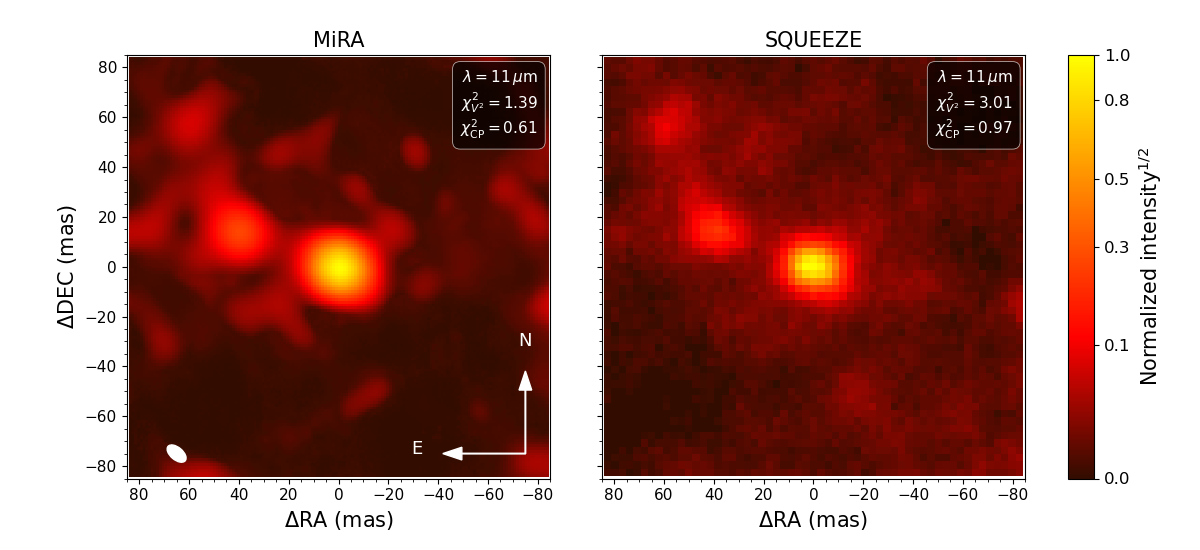}
    \caption{Square-root intensity maps of the $\pi^1$~Gru environment at 11\,$\mu$m, probing alumina and silicate dust. Left: image reconstructed using \texttt{PYRA}/\texttt{MYTHRA}; right: image reconstructed using \texttt{SQUEEZE}.}
    \label{fig:images}
\end{figure}

\FloatBarrier

\section{Orbit fitting}\label{appendix:binarys}

\begin{figure*}[!ht]
    \centering
    \includegraphics[width=\textwidth]{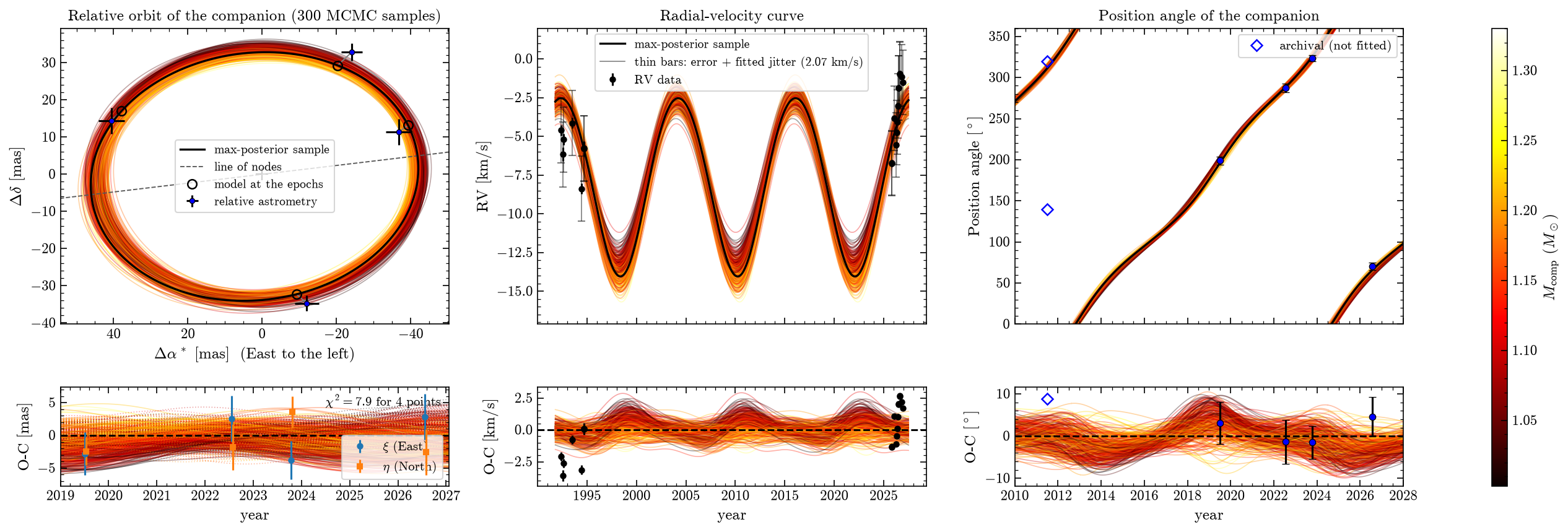}
    \caption{Left: Sky-projected relative orbit of $\pi^1$ Gru C around $\pi^1$ Gru A. Blue markers indicate the observed ALMA and MATISSE values used in the fit. Center: Radial-velocity curve of $\pi^1$ Gru A and the best-fitting Keplerian orbit. Black markers indicate the CORALIE measurements, while the blue ones refer to the CORAVEL data. Right: Position angle of the relative orbit of $\pi^1$ Gru C around $\pi^1$ Gru A. Blue markers indicate the observed values used in the fit, while the empty diamonds indicate the directions of elongation (with a $\pm180^\circ$ degeneracy) derived by \cite{Paladini2017}.}
    \label{fig:binarys_a}
\end{figure*}

\begin{figure*}[!ht]
    \centering
    \includegraphics[width=\textwidth]{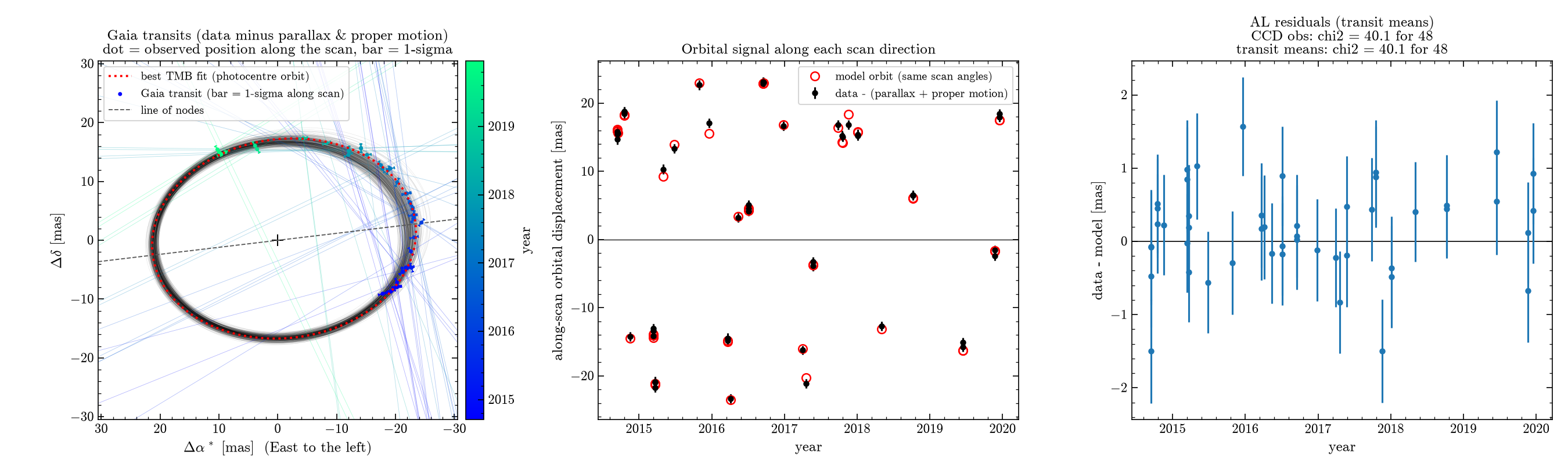}
    \caption{Fit of the Gaia DR4 epoch data. Left: Gaia transits (data - parallax and proper motion) of $\pi^1$ Gru A. Center: Orbital signal along each scan direction. Right: Along-scan (AL) residual after removing the orbital contribution. }
    \label{fig:binarys_b}
\end{figure*}

To fit the orbit, we use \texttt{BINARYS} (orBIt determiNAtion with Absolute and Relative astrometRY and Spectroscopy, \citealt{Leclec2023}), which adjusts together the residual abscissa from Hipparcos IAD data, the Gaia DR4 epoch data, and complementary observations from relative astrometry and radial velocity. For the radial velocity data, an additional jitter was added to the uncertainties of the measurements and fitted to account for the intrinsic variability of the AGB star. 
As \texttt{BINARYS} uses a gradient descent, we set the orbital solution derived by \cite{Esseldeurs2025} as starting values. The primary mass was fixed to $1.12\,\rm M_\odot$ \citep{Esseldeurs2025}. 
The orbital solution is taken as the median of the posterior distribution from the 4000 MCMC samples.
Fig.~\ref{fig:binarys_a} shows the comparison between the relative astrometric and radial-velocity measurements and the best-fitting orbital solutions. In all panels, the thick black line represents the highest-likelihood orbit, while the colored lines show 300 orbits randomly drawn from the posterior probability distribution. They are colored according to the secondary mass.

Fig. \ref{fig:binarys_b} shows the fit to the Gaia DR4 along-scan mean transits. 
The final fitted parallax is $\varpi$ = $6.32 \pm 0.15$ mas.
We note that the final residuals are bounded by $\pm 1$~mas and are likely caused by the pulsation- and convection-induced motion of the photocenter, which could be reduced by incorporating a more sophisticated treatment of the astrometric noise, as forward-modeled by \cite{Decin2026}.

\FloatBarrier

\section{Connection with the large-scale morphology}\label{appendix:ALMA_CO}

\begin{figure*}[!ht]
    \centering
    \includegraphics[width=0.70\textwidth]{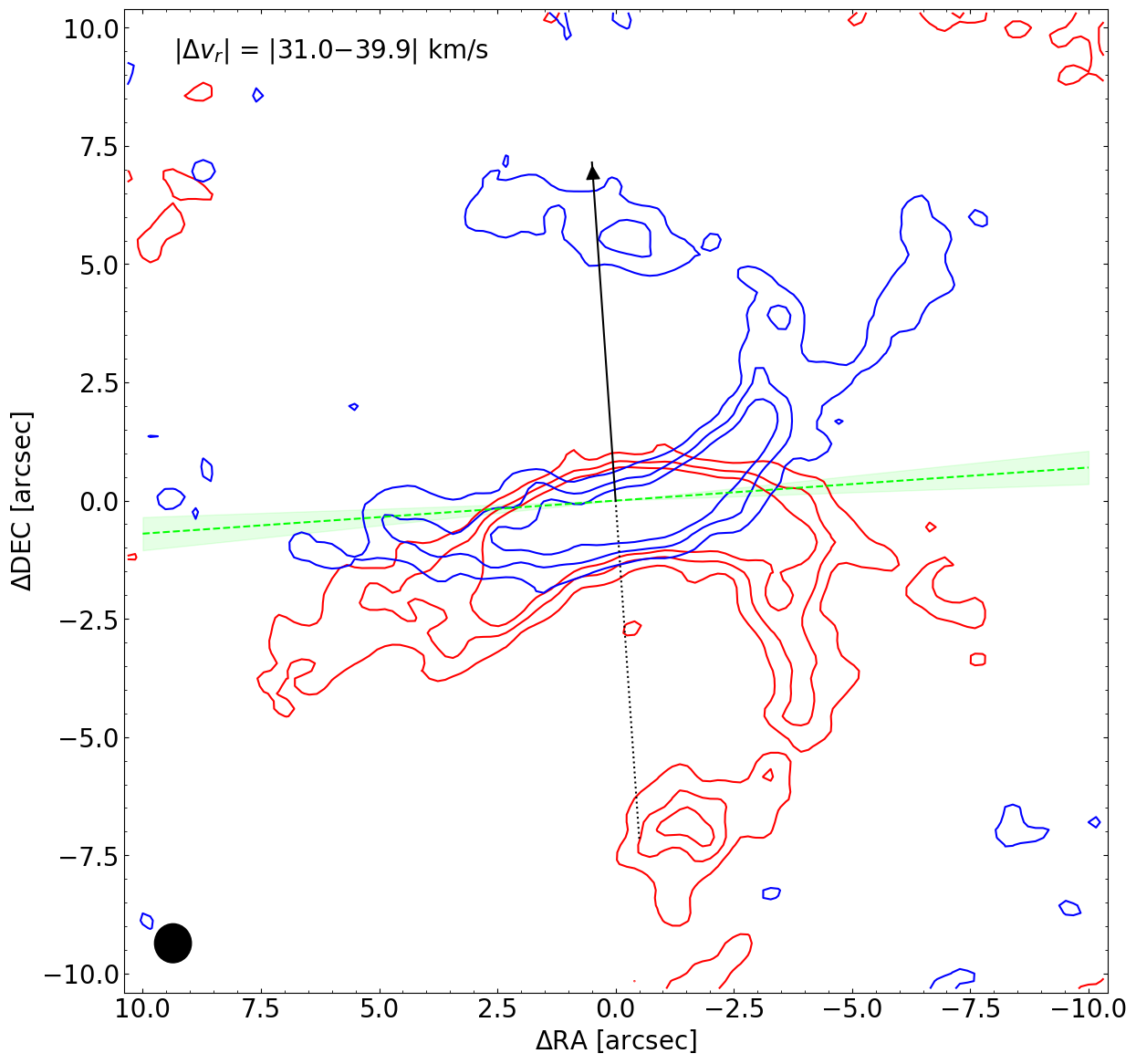}
    \caption{ALMA observations of the bipolar high-velocity outflow in the CO \(v=0,\ J=2-1\) transition (PI: L.Decin from 2018 observations). Projection of the blue- and red-shifted emission integrated over the absolute jet velocity ranges (30–40 km s\(^{-1}\)). The green line indicates the orbital line of nodes (\(\Omega = 94 \pm 2^\circ\)), while the black solid and dashed lines show the approaching and receding directions of the orbital angular momentum axis, respectively.}
    \label{fig:stereogram}
\end{figure*}

In Fig.\ref{fig:stereogram}, we show a stereogram view of the high velocity hourglass signature detected by \cite{Homan2020} in the CO \(v=0,\ J=2-1\) transition with ALMA (2018.1.00659.L. PI L. Decin). 
The blue (red) contours are drawn at 0.04, 0.08, and 0.12 Jy/beam in the integrated velocity range (-) $[30-40]$ km/s, adopting $v_{lsr} = -12$ km/s. The ALMA beam ($0.779''\times 0.824''$) is drawn in black in the bottom left corner.

\end{appendix}

\end{document}